\documentclass[10pt,journal]{IEEEtran}
\usepackage{amsmath,amsfonts}
\usepackage{array}
\usepackage[caption=false,font=normalsize,labelfont=sf,textfont=sf]{subfig}
\usepackage{textcomp}
\usepackage{stfloats}
\usepackage{url}
\usepackage{verbatim}
\usepackage{graphicx}
\usepackage{cite}
\usepackage{balance}

\usepackage{amsthm}
\usepackage{amssymb}
\usepackage{booktabs}
\usepackage{multirow}
\usepackage{xcolor}
\usepackage{float}
\usepackage[switch]{lineno}
\usepackage{algorithm}
\usepackage{algpseudocode}

\makeatletter
\DeclareRobustCommand{\sqcdot}{\mathbin{\mathpalette\morphic@sqcdot\relax}}
\newcommand{\morphic@sqcdot}[2]{%
  \sbox\z@{$\m@th#1\centerdot$}%
  \ht\z@=.33333\ht\z@
  \vcenter{\box\z@}%
}

\newtheorem{proposition}{Proposition}
\newtheorem*{proposition*}{Proposition}
\def\BibTeX{{\rm B\kern-.05em{\sc i\kern-.025em b}\kern-.08em
    T\kern-.1667em\lower.7ex\hbox{E}\kern-.125emX}}

\begin{document}

% \title{A Conditional Koopman World Model for Distribution-Aware Electricity Load Forecasting}
\title{PWM: Supply--Demand-Informed Conditional Koopman World Model for Probabilistic Electricity Forecasting}

\author{Bin Liu~\IEEEmembership{Member,~IEEE}, Guangyao Bei, Wei Lan, Guosheng Yin~\IEEEmembership{Senior Member,~IEEE} % <-this % stops a space
\thanks{Bin Liu and Wei Lan are with the Center of Statistical Research, Laboratory for Financial Data Intelligence and Innovation, Southwestern University of Finance and Economics, Guangyao Bei is with Petawatt Technology Co., Ltd.,  Guosheng Yin is with the School of Computing and Data Science,
University of Hong Kong. (Corresponding author: Bin Liu, E-mail: liubin@swufe.edu.cn) % <-this % stops a space
}
}

% \markboth{IEEE TRANSACTIONS ON xxx,~Vol.~1, No.~1, May~2026}%
% {}

% \IEEEpubid{0000--0000/00\$00.00~\copyright~2024 IEEE}

\maketitle

\begin{abstract}
Electricity load and price series exhibit a damped, repeatedly re-excited oscillation governed by supply--demand dynamics: daily and weekly cycles persist, while imbalances triggered by unit outages or extreme weather relax toward a temporary equilibrium. Encoding these two laws as latent dynamics remains largely unexplored in time-series forecasting. Existing models rarely impose such physics-informed inductive biases and therefore struggle to combine stable long-horizon rollouts, event-conditioned forecasting, and counterfactual simulation. We propose the Power World Model (PWM), a conditional Koopman world model for distribution-aware electricity forecasting. PWM constructs latent states through delay embedding and a Transformer encoder, and evolves them with a condition-affine Koopman generator that is structurally factorized into a positive-semidefinite imbalance-relaxation component and a skew-symmetric recurrence component advancing the supply--demand cycle. For admissible controls the induced discrete operator has spectral radius at most one, so latent imbalance magnitude cannot grow and long-horizon rollouts remain bounded by construction. Unlike conventional conditional forecasting methods that concatenate side information at the input layer, PWM embeds control signals into the transition generator, enabling event-conditioned forecasting and low-cost counterfactual rollouts with the same learned operator. A quantile head trained with pinball loss further yields distribution-aware probabilistic forecasts. Under a unified experimental protocol on multiple public benchmarks and a private electricity spot-market dataset, PWM achieves state-of-the-art point prediction accuracy over mainstream time-series models. Mechanism studies on synthetic load-shedding events further show that PWM improves prediction in extreme scenarios.
\end{abstract}

\section{Introduction}\label{sec:intro}

\IEEEPARstart{E}{lectricity} load and price series exhibit two coexisting temporal patterns (Figure~\ref{fig:arch}(a)). Daily and weekly cycles are nearly periodic: the state advances by a fixed phase at each step while the cycle amplitude persists. By contrast, sharp movements triggered by scarcity, unit outages, or extreme weather are transient, with their amplitude decaying toward the mean within a few steps. These two patterns---sustained supply--demand cycling and progressive relaxation of imbalance---are the observable signature of an underlying supply--demand dynamical system.

Both patterns follow from the dynamics of supply and demand, and reduce to two governing laws. First, an intensified supply--demand imbalance---triggered by extreme weather, abrupt load surges, or unit outages---is gradually relieved by grid-balancing operations such as unit redispatch, peak shaving and valley filling, and demand response. This excitation--relaxation cycle reduces the imbalance amplitude and constitutes \emph{imbalance relaxation}. Second, the alternation between intensification and relief recurs over time as weather and demand vary, sustaining \emph{recurrent supply--demand cycling}. Together these two laws produce a damped, repeatedly re-excited oscillation of supply--demand imbalance~\cite{feynman1964lectures}: balancing relaxes each excited imbalance while recurring shocks renew the cycle, keeping fluctuations bounded~\cite{wang2025ude}. These two laws thus constitute the intrinsic dynamics of the electricity system---the physics that any model of this system must learn.

Viewed through the lens of world models, forecasting is not merely curve fitting but learning the latent dynamics that govern how a system evolves and reacts to interventions~\cite{ha2018world,hafner2019planet}. Motivated by this perspective, we treat the two supply--demand laws above as the intrinsic dynamics that a physics-informed electricity world model should learn, and build a model that reproduces them explicitly rather than merely approximating their output. Existing forecasting models, however, do not take this view. Patching transformers, inverted transformers, and 2D-folding convolutional neural networks (CNNs)~\cite{ref2,ref3,ref4,ref9} offer strong representational capacity but impose no constraint that the latent dynamics relax imbalance while sustaining supply--demand cycles; they also process inputs unconditionally and therefore cannot incorporate external control events such as planned load shedding and unit outages~\cite{ref5}. Koopman-based methods~\cite{ref10,ref11,ref12,ref13,ref14} constrain latent dynamics to be linear and thus improve temporal stability, but their parameterizations do not encode the two supply--demand laws: strictly unitary transitions preserve cycle amplitude but cannot relax imbalance, in conflict with the mean-reverting behavior of electricity series~\cite{wang2025ude}, whereas unconstrained operators can produce transient amplification and long-horizon instability even when the spectral radius is bounded. Recent generator-based Koopman networks~\cite{su2026koopgen} impose structured generator decompositions for continuous-spectrum chaotic dynamics, yet learn autonomous, state-dependent operators and do not address exogenous control conditions or distribution-aware electricity forecasting.

Building on this world-model perspective, we propose PWM (Power World Model), a conditional Koopman world model for distribution-aware electricity forecasting. Following the Koopman line of work~\cite{ref6,ref7} and the universal-delay-embedding backbone~\cite{wang2025ude}, PWM constructs latent states via delay embedding and Transformer encoding, and evolves them with a condition-affine Koopman transition. Its generator is structurally decomposed into a relaxation component that can only reduce latent imbalance and a recurrence component that advances the supply--demand cycle, with the spectral radius constrained inside the unit circle; both laws are therefore encoded by construction rather than learned implicitly. External control conditions are embedded directly into the transition operator as dynamic modulators instead of being concatenated with the input, which supports event-conditioned forecasting and low-cost counterfactual rollouts. A quantile prediction head trained with pinball loss further yields probabilistic forecasts.

Existing world models~\cite{ha2018world,hafner2019planet} learn latent dynamics from high-dimensional sensory inputs for planning in reinforcement-learning environments, with transitions learned as black boxes and no explicit guarantee of imbalance relaxation, cycle preservation, or spectral boundedness. PWM differs from this line of work in three respects. First, it is tailored to electricity series and encodes the two supply--demand laws directly into the Koopman generator via a relaxation--recurrence decomposition with a bounded spectral radius, so long-horizon stability holds by construction. Second, it treats control events as modulators of the transition operator rather than as inputs to a downstream policy, enabling event-conditioned forecasting and counterfactual rollouts. Third, it produces distribution-aware probabilistic forecasts through a quantile head, instead of the deterministic reconstructions or reward-driven rollouts typical of RL-oriented world models.

The contributions of this work are as follows:
\begin{enumerate}
\item We formulate two supply--demand laws---balancing-induced imbalance relaxation and recurrent supply--demand cycling---as the intrinsic dynamics that a physics-informed electricity world model should learn, and derive from them a structural inductive bias that enforces both laws by construction.
\item We propose a relaxation--recurrence Koopman parameterization whose relaxation part is positive semidefinite by construction, structurally guaranteeing bounded latent dynamics under admissible controls.
\item We integrate control signals into transition dynamics, enabling effective event-conditioned forecasting and low-cost counterfactual simulation.
\item We validate PWM on diverse public benchmarks and a private electricity spot-market dataset, showing consistent superiority over mainstream time-series models.
\end{enumerate}

\section{Related Work}\label{sec:related}

\subsection{Architectural Inductive Biases in Deep Forecasting}

Long-term time-series forecasting (LTSF) has progressed through a series of structural priors on temporal data. DLinear shows that a trend--seasonal decomposition followed by a linear mapping outperforms many Transformer variants on standard benchmarks~\cite{ref2}. Token-based designs reorganize the input before attention: PatchTST segments each variate into patches and applies self-attention under channel independence~\cite{ref3}, and iTransformer attends across variates rather than across time~\cite{ref4}. Scale-based methods exploit temporal resolution, with TimeMixer mixing information across resolutions~\cite{ref8} and TimeMixer++ extending this to a multi-scale, multi-periodicity pattern machine that supports forecasting, imputation, and classification in one architecture~\cite{timemixerpp}. CycleNet models periodicity directly by learning recurrent cycles and forecasting their residuals with a shallow backbone~\cite{cyclenet}. Pretraining has also entered the field: Chronos quantizes values into tokens and trains a language-model backbone to produce probabilistic predictions~\cite{chronos2}.

These methods impose different priors on patches, scales, periods, and cross-variate dependence, but they share a supervised input-to-output formulation. Future values are decoded directly from the lookback window, without an explicit latent state whose evolution obeys a dynamics law. As a result, they offer no structural guarantee on the stability of iterated rollouts, and an external control signal can only modify the input to a fixed mapping rather than the dynamics themselves. We adopt the official implementations of the benchmarked models for a fair comparison.

\subsection{Koopman Operators and State-Space Reconstruction}

A complementary line of work formulates forecasting as the identification of latent dynamics. Koopman operator theory provides the basis: nonlinear evolution admits a linear representation on a space of measurement functions, and dynamic mode decomposition with its variants gives practical finite-dimensional approximations~\cite{brunton2021modern}. The central problem is to choose measurement functions that yield a tractable yet faithful invariant subspace. Koopa separates time-variant from time-invariant components with a Fourier filter and learns hierarchical, context-aware Koopman predictors~\cite{ref10}. SKOLR establishes the equivalence between a structured Koopman operator acting on lagged observations and a linear RNN update, implemented as a parallel RNN stack~\cite{ref13}. KoNODE models the evolution of ODE parameters within a Koopman-driven neural ODE~\cite{ref11}. FlowMixer imposes constrained nonnegative mixing layers whose Kronecker--Koopman eigenmodes allow the prediction horizon to be changed algebraically~\cite{ref12}; DeepKoopFormer couples a Transformer encoder to a spectrally constrained Koopman propagator with Lyapunov-style energy regularization~\cite{ref14}.

Delay embedding provides a second route to the latent state. Grounded in Takens' embedding theorem, the Universal Delay Embedding (UDE) backbone forms Hankel sub-space patches from lagged observations, processes them with self-attention, and predicts linearly in the resulting Koopman space~\cite{ref16}. PWM follows this line and departs from explicit period-anchored constructions in two respects. TimesNet folds the series along dominant Fourier periods into 2D tensors and applies 2D convolutions to capture intra- and inter-period variation~\cite{ref9}; the periods are fixed at inference time and the model is a non-recurrent encoder--decoder, so each prediction depends on the input window alone. PWM instead lets the learned generator spectrum determine which oscillatory modes persist, and evolves the state with a recurrence whose spectral radius is bounded. This supports long-horizon rollouts and condition changes from a single trained model.

Stability is obtained in different ways across these methods. Most Koopman forecasters learn an autonomous operator that depends only on the latent state. Where spectral control is imposed, it is either a hard-unitary constraint, which preserves the latent norm but removes amplitude decay, or a post-hoc penalty, which does not bound the operator norm. PWM parameterizes the generator so that one component can only relax latent supply--demand imbalance and the other can only circulate it, giving a spectral bound by construction under admissible controls (Section~\ref{sec:param}).

\subsection{Structure-Preserving Dynamics and World Models}

Physical knowledge can enter a learner through its objective or through its parameterization. The first route is systematized in physics-informed machine learning~\cite{karniadakis2021piml} and exemplified by physics-informed neural networks, which enforce PDE residuals during training~\cite{raissi2019pinn}. The second builds the constraint into the parameterization so that the physical property holds by construction. PWM takes the second route: its relaxation--recurrence generator enforces positive semidefiniteness of the relaxation component by a factorization rather than leaving it to the optimizer.

Latent world models learn compact dynamics from high-dimensional observations for planning and counterfactual reasoning. Ha and Schmidhuber learn a latent world model together with a controller in an RL setting~\cite{ha2018world}; PlaNet learns latent dynamics from pixels for planning~\cite{hafner2019planet}; Dreamer-V3 scales latent-imagination agents to a broad range of control tasks~\cite{hafner2025dreamer3}. These models treat the transition as a black box and provide no guarantee that amplitude is preserved or dissipated over long rollouts. PWM adopts the premise that prediction requires a state and its dynamics, but instantiates it for electricity series with a structured operator and a distributional output rather than for RL planning with reward-driven rollouts.

The structurally closest work is KoopGen~\cite{su2026koopgen}, which represents continuous-spectrum dynamics through a state-dependent family of Koopman generators and uses the Cartesian decomposition of a generator into skew-adjoint and self-adjoint parts to separate conservative transport from irreversible dynamics. PWM shares the idea of factorizing a generator into components with distinct roles, but differs in objective and in the meaning of the constraint. KoopGen addresses autonomous chaotic systems: its gating depends on the current latent state, and its self-adjoint component is unrestricted in sign because chaotic stretching requires both growth and decay. PWM addresses a controllable electricity system: the generator is affine in an exogenous control sequence supplied at inference time, and the relaxation component is constrained positive semidefinite to encode that grid balancing can only reduce, never amplify, supply--demand imbalance. The guarantee is therefore conditional on control admissibility rather than universal, and it supports event-conditioned forecasting and counterfactuals rather than spectrum reconstruction. A point-by-point comparison is given in Section~\ref{sec:param}.

\subsection{Conditioning, Control, and Distributional Forecasting}

Operational forecasting typically concerns systems subject to external interventions. In general LTSF, known future covariates are concatenated with the history at the input layer and processed by a shared encoder; the Temporal Fusion Transformer is a representative design that separates static, observed, and known-future inputs and emits quantile predictions~\cite{tft}. Probabilistic forecasting has a longer history: DeepAR learns autoregressive predictive distributions over related series~\cite{deepar}, and Chronos samples trajectories from a pretrained token-level model~\cite{chronos2}. In these approaches the condition changes the input to a fixed mapping and leaves the dynamics unchanged.

Conditioning the dynamics themselves follows from Koopman control theory. Proctor et al.\ extend Koopman analysis to systems with inputs and control~\cite{proctor2018}, and Peitz et al.\ show that interpolating Koopman generators is exact for control-affine systems and use this for model predictive control~\cite{peitz2020mpc}. PWM brings this principle into probabilistic electricity forecasting by modulating the generator inside the transition operator, so that substituting an alternative condition produces a different rollout from the same trained model in one additional forward pass. In the power-systems literature, demand-response-aware and scenario-based operational forecasting are active topics~\cite{ref5,ref15}; these approaches treat interventions as features or sampled scenarios rather than as operators that reshape system dynamics. Within this setting, PWM combines a condition-affine generator, a structural spectral bound, and distributional quantile outputs.

\section{Methodology}\label{sec:method}
Let $\mathbf{x}_t=(x_t^{(1)},\dots,x_t^{(C)})^{\top}\in\mathbb{R}^{C}$ denote the $C$ observed channels at time $t$; the channels to be forecast and any exogenous channels are stacked in the same vector, and channel $C$ is price. For a training instance indexed by batch $b$ with anchor time $t_b$, define the lookback (input) window and the forecast (target) window as
\begin{equation}\label{eq:windows}
    \begin{aligned}
        \mathbf{X}_b &=[\mathbf{x}_{t_b-L+1};\dots;\mathbf{x}_{t_b}]\in\mathbb{R}^{L\times C},\\
        \mathbf{Y}_b &=[\mathbf{x}_{t_b+1};\dots;\mathbf{x}_{t_b+h}]\in\mathbb{R}^{h\times C},
    \end{aligned}
\end{equation}
so that $\mathbf{Y}_b$ contains the future values of the same channels as $\mathbf{X}_b$. Let $\mathbf{u}_t\in\mathbb{R}^{C_u}$ be the exogenous condition vector with components $u_t^{(j)}$, and $\mathbf{U}_b=[\mathbf{u}_{t_b+1};\dots;\mathbf{u}_{t_b+h}]\in\mathbb{R}^{h\times C_u}$ its horizon sequence. Let $\mathcal{Q}=\{0.1,0.5,0.9\}$ be the quantile set and $\mathcal{H}=\{96,192,336,720\}$ the set of prediction horizons. Conditional probabilistic forecasting learns
\begin{equation}\label{eq:task}
\hat{\mathbf{Y}}_b^{(q)}=f_{\theta}^{(q)}\big(\mathbf{X}_b,\mathbf{U}_b\big),\qquad q\in\mathcal{Q},
\end{equation}
where $\hat{\mathbf{Y}}_b^{(q)}\in\mathbb{R}^{h\times C}$ is the $q$-th predictive quantile of the target window. Throughout, $L$ is the lookback length, $h\in\mathcal{H}$ the horizon, $d$ the latent dimension, and $k_{\mathrm{ref}}$ the number of latent refinement steps.

% ============================================================================
% PART 1 -- REVISED \subsection{Model}
% Supply--demand terminology throughout; D = relaxation, S = recurrence;
% sign convention G = -(D+S) matches all figures. All \label keys preserved.
% ============================================================================
\subsection{Model}
\begin{figure*}[!t]
\centering
\includegraphics[width=\linewidth]{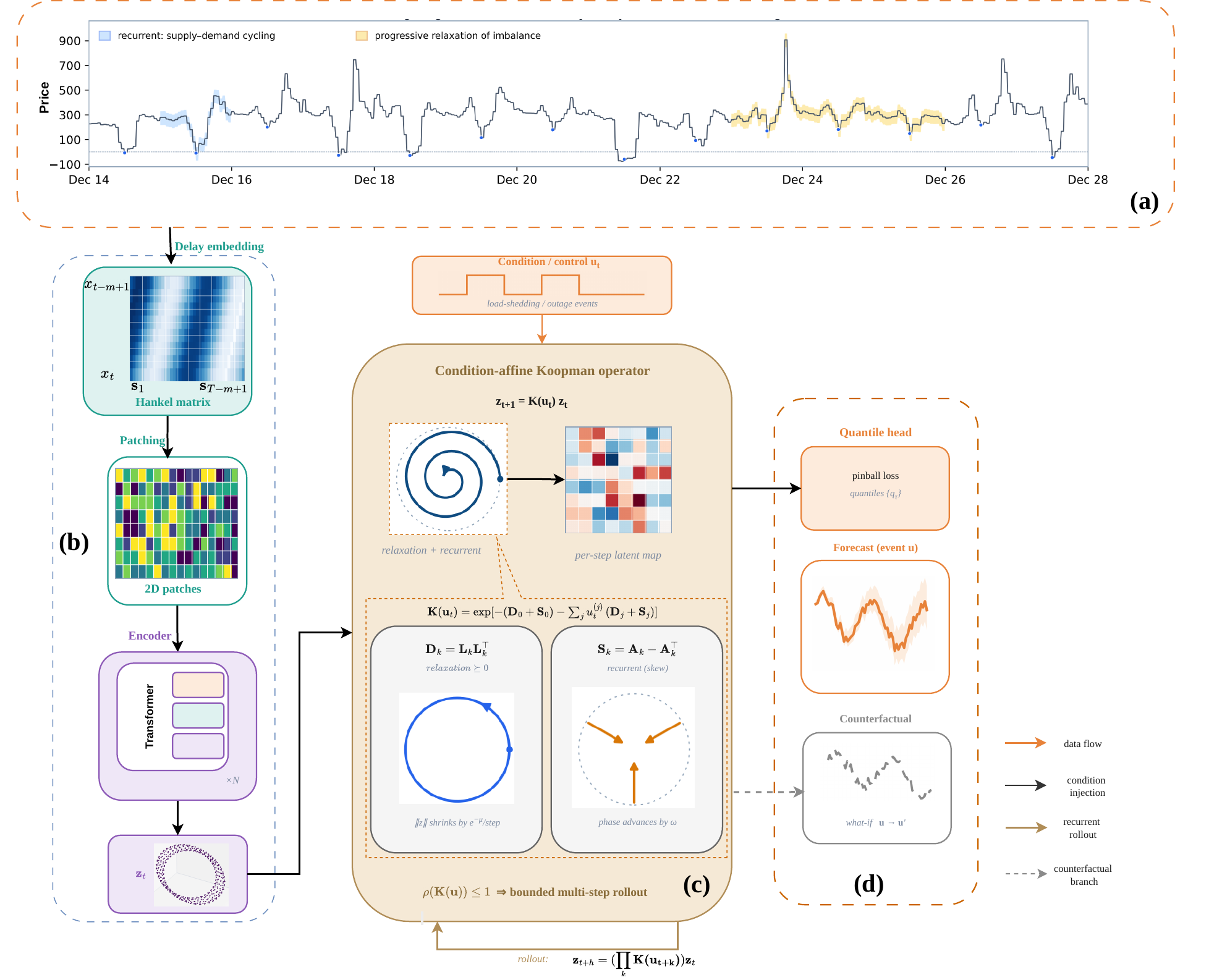}
\caption{The PWM architecture. (a) Raw input; for clarity, only one representative channel is shown and the others are omitted. (b) The input is delay-embedded and mapped to a latent representation $\mathbf{z}_t$ via feature extraction. (c) Conditioning is incorporated into the latent generator: a relaxation operator $\mathbf{D}(\mathbf{u})$ reduces latent imbalance magnitude and a recurrence operator $\mathbf{S}(\mathbf{u})$ circulates the state, giving $\rho(\mathbf{K}(\mathbf{u}))\leq 1$ whenever $\mathbf{D}(\mathbf{u})\succeq 0$. (d) Distribution-aware forecasting.}
\label{fig:arch}
\end{figure*}

PWM instantiates the conditional forecasting task of Eq.~(\ref{eq:task}) as a world model of the electricity system. Section~\ref{sec:intro} identified two supply--demand laws that govern this system: (i) once a supply--demand imbalance is excited by a shock, balancing actions such as unit redispatch, peak shaving and demand response progressively \emph{relax} it; and (ii) weather- and load-driven shocks recur, so the tension between supply and demand alternates between intensified and relieved states in a quasi-periodic manner. We encode these laws as a \emph{relaxation--recurrence} latent generator: the first law constrains one part of the generator to decrease a latent imbalance magnitude, and the second law gives the remaining part the role of circulating the state without changing that magnitude. The architecture proceeds in four stages (Fig.~\ref{fig:arch}(b)--(d)): (i) delay embedding and patch tokenization of the channels (Fig.~\ref{fig:arch}(b)); (ii) a Transformer encoder mapping the delay vectors to a finite-dimensional latent state $\mathbf{z}_t^{(c)}\in\mathbb{R}^{d}$ per channel, in a subspace where the supply--demand dynamics are approximately linear; (iii) a condition-affine latent generator with the relaxation--recurrence parameterization of Section~\ref{sec:param} (Fig.~\ref{fig:arch}(c)); (iv) a quantile head decoding predictive quantiles of the target window. The multi-regime extension of Section~\ref{sec:mode} is a general formulation; all experiments reported here use the single-regime instantiation $M=1$ with an inactive gate (Section~\ref{sec:impl}).

\paragraph{Input Encoding}\label{sec:enc}
Continuous channels (time-series) are encoded through delay embedding with embedding length $m$ and unit lag, forming a Hankel matrix that is split into 2D patches, projected, and position-encoded, following the UDE protocol~\cite{wang2025ude}. Condition channels are encoded separately: continuous controls (AGC set-points, reactive power) follow the same embedding path but carry a control-type token. All tokens are aggregated per time step into the condition vector $\mathbf{u}_t\in\mathbb{R}^{C_u}$ used by the transition layer; in the experiments of Section~\ref{sec:impl}, $C_u=1$ and the scalar condition $u_b$ is held constant over the horizon.

\paragraph{Condition-Affine Latent Transition}\label{sec:trans}
The core transition is affine \emph{in the generator}: for each channel $c$,
\begin{equation}
    \begin{aligned}
        \mathbf{z}_{t+1}^{(c)} &= \mathbf{K}(\mathbf{u}_t)\,\mathbf{z}_t^{(c)},\\
        \mathbf{K}(\mathbf{u}_t)&=\exp\!\big(\mathbf{G}(\mathbf{u}_t)\big),
        \mathbf{G}(\mathbf{u}_t)=\mathbf{G}_0+\sum_{j=1}^{C_u} u_t^{(j)}\,\mathbf{G}_j,
    \end{aligned}
\end{equation}
where $\mathbf{G}_0$ is the zero-condition generator and $\mathbf{G}_j$ the contribution of condition channel $j$. The affine dependence is on $\mathbf{G}=\log\mathbf{K}$, which preserves the spectral bound derived below; an affine dependence on $\mathbf{K}$ itself would not. Multi-step forecasting under a known future condition sequence is the ordered operator product
$\mathbf{z}_{t+h}^{(c)}=\mathbf{K}(\mathbf{u}_{t+h-1})\cdots\mathbf{K}(\mathbf{u}_{t})\,\mathbf{z}_t^{(c)}$.
Under a constant condition this reduces to the operator power $\mathbf{K}(\mathbf{u})^h$; PWM instead decodes all horizons directly from a latent refined by a fixed exponent $k_{\mathrm{ref}}$, which is decoupled from $h$ (see ``Note on $k_{\mathrm{ref}}$''). Because conditioning lives inside the generator, a counterfactual that replaces $\mathbf{u}$ by an alternative $\mathbf{u}'$ requires one additional forward pass with the same learned operator.

\paragraph{Relaxation--Recurrence Parameterization}\label{sec:param}
Let $E(\mathbf{z})=\tfrac12\|\mathbf{z}\|_2^2$ denote the magnitude of latent supply--demand imbalance. The first supply--demand law requires that balancing alone cannot increase this magnitude, i.e., $\dot E=\mathbf{z}^{\top}\mathbf{G}\mathbf{z}\leq 0$ under balancing; the second law requires a component that circulates the imbalance state through its cycle while leaving its magnitude unchanged. Any real generator splits uniquely as
\begin{equation}
\mathbf{G}=-(\mathbf{D}+\mathbf{S}),\qquad
\mathbf{D}=-\frac{\mathbf{G}+\mathbf{G}^{\top}}{2},\qquad
\mathbf{S}=\frac{\mathbf{G}^{\top}-\mathbf{G}}{2},
\end{equation}
where $\mathbf{D}$ is symmetric and $\mathbf{S}$ is skew-symmetric. Imposing $\mathbf{D}\succeq 0$ and no sign restriction on $\mathbf{S}$ therefore implements the two laws by construction: $\mathbf{D}$ can only relax the imbalance, whereas $\mathbf{S}$ only advances its phase. A generator restricted to be skew-symmetric would encode recurrence but forbid relaxation, and hence fail to represent the mean reversion of electricity series.

Mapping to discrete time via the matrix exponential gives the \emph{structurally stable conditional generator},
\begin{equation}
\mathbf{K}(\mathbf{u}_t)=\exp\!\Big[-\Big(\mathbf{D}_0+\sum_{j} u^{(j)}_t\,\mathbf{D}_j\Big)
-\Big(\mathbf{S}_0+\sum_{j} u^{(j)}_t\,\mathbf{S}_j\Big)\Big],
\label{eq:gen}
\end{equation}
where the relaxation matrices $\mathbf{D}_k=\mathbf{L}_k\mathbf{L}_k^{\top}$ ($\mathbf{L}_k\in\mathbb{R}^{d\times p}$, $p\leq d$, low-rank) are positive semidefinite and the recurrence matrices $\mathbf{S}_k=\mathbf{A}_k-\mathbf{A}_k^{\top}$ ($\mathbf{A}_k\in\mathbb{R}^{d\times d}$) are skew-symmetric by construction. Both $\mathbf{L}_k$ and $\mathbf{A}_k$ are learnable parameters. Note the sign convention in Eq.~(\ref{eq:gen}) is $\mathbf{G}=-(\mathbf{D}+\mathbf{S})$, matching the decomposition above; because $\mathbf{S}$ is skew-symmetric and parameterized by a free $\mathbf{A}_k$, the sign with which it enters the generator is absorbable into $\mathbf{A}_k$ and entails no restriction.

The two components play distinct roles rooted in the supply--demand laws. The skew-symmetric part $\mathbf{S}(\mathbf{u})$ is a pure recurrence: it reorients the latent state while leaving its imbalance magnitude unchanged, since $\mathbf{z}^{\top}\mathbf{S}(\mathbf{u})\mathbf{z}=0$ for every $\mathbf{z}$; this is the periodic alternation between intensified and relieved tension (Fig.~\ref{fig:arch}(a),(c)). The symmetric positive-semidefinite part $\mathbf{D}(\mathbf{u})$ is a pure relaxation: for every state, $\frac{d}{dt}\|\mathbf{z}\|^2=-2\mathbf{z}^{\top}\mathbf{D}(\mathbf{u})\mathbf{z}\leq 0$, so grid balancing drains the imbalance and pulls the state back toward a temporary supply--demand equilibrium (Fig.~\ref{fig:arch}(a),(c)). Equivalently, in discrete time each mode contributes an eigenvalue $\lambda=e^{-\rho+\mathrm{j}\omega}$ whose magnitude $|\lambda|=e^{-\rho}$ is set by $\mathbf{D}$ (the per-step relaxation rate, $\rho\geq 0$) and whose phase $\angle\lambda=\omega$ is set by $\mathbf{S}$ (the per-step phase advance of the supply--demand cycle) (Fig.~\ref{fig:arch}(b) and Fig.~\ref{fig:ett_kj}).

\paragraph{Multi-Regime Extension and Event Gating}\label{sec:mode}
PWM can learn a small library of $M$ base generators rather than a single one, each an independent instance of the structurally stable form of Eq.~(\ref{eq:gen}): regime $m$ carries its own relaxation and recurrence matrices $\mathbf{D}_{m,k}=\mathbf{L}_{m,k}\mathbf{L}_{m,k}^{\top}\succeq 0$ and $\mathbf{S}_{m,k}=\mathbf{A}_{m,k}-\mathbf{A}_{m,k}^{\top}$, with $k=0$ the zero-condition part and $k=j$ the contribution of condition channel $j$. An event gating network $g_{\mathrm{gate}}(\mathbf{z}_t,\mathbf{u}_t)$ produces regime weights $\alpha_m(t)\geq 0$ with $\sum_m \alpha_m(t)=1$, and the transition operator is their convex mixture:
\begin{equation}
\mathbf{K}(\mathbf{u}_t) = \sum_{m=1}^{M} \alpha_m(t)\, \mathbf{K}_m(\mathbf{u}_t),
\label{eq:mode}
\end{equation}
where $\mathbf{K}_m(\mathbf{u}_t)=\exp\!\big[-(\mathbf{D}_{m,0}+\sum_j u^{(j)}_t\mathbf{D}_{m,j})-(\mathbf{S}_{m,0}+\sum_j u^{(j)}_t\mathbf{S}_{m,j})\big]$. Eq.~(\ref{eq:gen}) is thus the single-regime case $M{=}1$. The gate is implemented as a single hidden-layer MLP with $\tanh$ activation followed by a softmax over the $M$ regimes, $\alpha_m(t)=\exp(l_m(t))/\sum_{m'}\exp(l_{m'}(t))$, with logits $\mathbf{l}(t)=\mathbf{W}_2\tanh(\mathbf{W}_1[\mathbf{z}_t;\mathbf{u}_t]+\mathbf{b}_1)+\mathbf{b}_2$, where $[\cdot;\cdot]$ denotes concatenation.
% As noted above, the experiments use M=1, so the gate is inactive there; this extension is included for completeness and is not needed for the reported results.

\begin{proposition}[Spectral bound]\label{prop:spectral}
If $\mathbf{D}(\mathbf{u}_t)=\mathbf{D}_0+\sum_j u^{(j)}_t\mathbf{D}_j\succeq 0$ --- e.g., if all condition weights satisfy $u^{(j)}_t\geq 0$ --- then for every such condition sequence $\rho(\mathbf{K}(\mathbf{u}_t))=\max_i|\lambda_i|\leq 1$, where $\lambda_i=\exp(-\rho_i+\mathrm{j}\omega_i)$ with $\rho_i\geq 0$ the relaxation rate of mode $i$ and $\omega_i$ its cycle frequency. Hence the unforced latent imbalance magnitude is non-increasing and long-horizon rollouts are bounded; relaxing modes decay as $\exp(-\rho_i h)$, while neutral modes cycle without growing.
\end{proposition}
When a control channel is signed (e.g., bidirectional AGC set-points), its contribution is shifted or split into nonnegative components so that $\mathbf{D}(\mathbf{u}_t)\succeq 0$ remains satisfied; the bound is not claimed for arbitrary negative $u^{(j)}_t$.

The bound can be extended from the single operator of Eq.~(\ref{eq:gen}) to the multi-regime extension of Eq.~(\ref{eq:mode}). Every regime member $\mathbf{K}_m(\mathbf{u}_t)$ carries the same relaxation--recurrence generator structure, so under the same condition on the condition weights---applied to every member---the symmetric part of each generator is negative semidefinite, the Euclidean norm is non-increasing along the flow $\dot{\mathbf{z}}=\mathbf{G}\mathbf{z}$, and $\|\mathbf{K}_m(\mathbf{u}_t)\|_2\leq 1$. Since the gate weights are nonnegative and sum to one, the triangle inequality gives $\|\mathbf{K}(\mathbf{u}_t)\|_2\leq\sum_m\alpha_m(t)\|\mathbf{K}_m(\mathbf{u}_t)\|_2\leq 1$, whence $\rho(\mathbf{K}(\mathbf{u}_t))\leq\|\mathbf{K}(\mathbf{u}_t)\|_2\leq 1$. The argument is necessarily posed at the norm level: the spectral radius is not convex in the matrix, so a convex combination of matrices with $\rho\leq 1$ can itself have $\rho>1$---which is why Eq.~(\ref{eq:mode}) mixes operators built from structured generators rather than free operators. The per-eigenvalue reading $\lambda_i=e^{-\rho_i+\mathrm{j}\omega_i}$ holds within each member; the mixture guarantees only the aggregate bound.

\paragraph{Conditional Forecasting}
The relaxation--recurrence split is structurally related to the Cartesian decomposition employed by Koopman generator networks~\cite{su2026koopgen}, which separate a skew-adjoint component for conservative transport from a self-adjoint component for irreversible dynamics. PWM differs from this line of work in three task-driven respects. First, KoopGen learns an \emph{autonomous, state-dependent} generator by gating fixed operators on the current latent state; PWM makes the generator \emph{condition-affine}, so it is modulated by an exogenous control sequence supplied at inference time, and replacing $\mathbf{u}$ by a hypothetical $\mathbf{u}'$ yields a counterfactual rollout from the same trained model. Second, the structural constraint in PWM is tied to a domain quantity: $\mathbf{D}(\mathbf{u})\succeq 0$ encodes that grid balancing can only relax supply--demand imbalance, and the guarantee is stated conditionally on the sign of the controls rather than for arbitrary negative inputs; KoopGen's self-adjoint experts are unrestricted in sign and are used to represent stretching as well as damping in chaotic systems. Third, PWM is a probabilistic, direct multi-horizon forecaster trained with pinball loss and without latent-trajectory supervision, whereas KoopGen reconstructs continuous-spectrum dynamics with a Sobolev loss that includes an explicit latent-consistency term. These differences reflect different objectives---learning a controllable electricity world model versus reconstructing chaotic dynamical systems---rather than a different algebraic decomposition.

\paragraph{Training with synthetic event injection.}\label{sec:event}
During training, each batch undergoes synthetic event injection: with probability $p_{\mathrm{ev}}$ we sample a duration $d_{\mathrm{ev}}\sim U(8,24)$ steps and a channel subset $\mathcal{S}\subset\{1,\dots,C\}$ of size $\lfloor C/4\rfloor$, scale the tail of the input window and the head of the target window by $1-\eta$ on those channels, and set the scalar condition to $u_b=\eta$ for the whole horizon ($u_b=0$ otherwise). The model then removes the series level by subtracting the last observed value $\mathbf{x}_{\mathrm{last}}=\mathbf{X}_b[L-1,:]$, builds per-channel delay-embedding tokens $\mathbf{z}^{(0)}_c=\mathrm{LN}(\mathbf{W}_{\mathrm{in}}\bar{\mathbf{X}}_{:,c})$, and encodes them with the Transformer into per-channel latents $\mathbf{z}^{(1,c)}$, stacked as $\mathbf{Z}^{(1)}=[\mathbf{z}^{(1,1)};\dots;\mathbf{z}^{(1,C)}]\in\mathbb{R}^{C\times d}$. Each latent is advanced by $k_{\mathrm{ref}}$ applications of the condition-affine operator $\mathbf{K}(u_b)=\exp[-(\mathbf{D}_0+u_b\mathbf{D}_1)-(\mathbf{S}_0+u_b\mathbf{S}_1)]$ with $\mathbf{D}_k=\mathbf{L}_k\mathbf{L}_k^{\top}$ and $\mathbf{S}_k=\mathbf{A}_k-\mathbf{A}_k^{\top}$; for each horizon, a quantile head decodes the increments $\boldsymbol{\Delta}_{k,q}^{(c)}$ from the refined latent $\tilde{\mathbf{z}}^{(c)}=\mathbf{K}(u_b)^{k_{\mathrm{ref}}}\mathbf{z}^{(1,c)}$ and the residual embedding $\mathbf{r}=\mathrm{GELU}(\mathbf{W}_r\mathbf{x}_{\mathrm{last}})$, and re-levels the forecasts as $\hat{\mathbf{y}}_{t_b+k}^{(q,c)}=\mathbf{x}_{\mathrm{last}}^{(c)}+\Delta_{k,q}^{(c)}$, collecting $\hat{\mathbf{Y}}_b^{(q)}=[\hat{\mathbf{y}}_{t_b+1}^{(q)};\dots;\hat{\mathbf{y}}_{t_b+h}^{(q)}]$. The training loss is the sum of pinball losses over all quantiles plus twice the MSE of the median forecast,
\begin{equation}\label{eq:loss}
\mathcal{L}=\sum_{q\in\mathcal{Q}}\mathrm{pinball}_q(\hat{\mathbf{Y}}_b^{(q)},\mathbf{Y}_b)+\gamma\,\mathrm{MSE}(\hat{\mathbf{Y}}_b^{(0.5)},\mathbf{Y}_b),\qquad \gamma=2.
\end{equation}

% ============================================================================
% PART 2 -- REVISED \subsection{PWM implementation}
% ============================================================================
\subsection{PWM implementation}\label{sec:impl}
\textbf{Forward computation.} Given a lookback window $\mathbf{X}\in\mathbb{R}^{L\times C}$ ($L=96$), the model computes forecasts in six steps:
\begin{enumerate}
\item \emph{Level removal (RevIN-style residual).} $\mathbf{x}_{\mathrm{last}}=\mathbf{X}[L-1,:]\in\mathbb{R}^{C}$; $\bar{\mathbf{X}}=\mathbf{X}-\mathbf{1}_{L}\mathbf{x}_{\mathrm{last}}^{\top}$.
\item \emph{Delay-embedding tokenization.} Each channel's $L$-step history is projected by a shared linear layer with layer norm: $\mathbf{z}_c^{(0)}=\mathrm{LN}(\mathbf{W}_{\mathrm{in}}\,\bar{\mathbf{X}}_{:,c})$, $\mathbf{W}_{\mathrm{in}}\in\mathbb{R}^{d\times L}$, $d=128$, giving $\mathbf{Z}^{(0)}=[\mathbf{z}_1^{(0)};\dots;\mathbf{z}_C^{(0)}]\in\mathbb{R}^{C\times d}$.
\item \emph{Cross-channel Transformer encoder.} $\mathbf{Z}^{(1)}=\mathrm{TransformerEncoder}(\mathbf{Z}^{(0)})$ over the $C$ channel tokens with $n_{\mathrm{lyr}}=2$ layers, $n_{\mathrm{head}}=4$ heads, feed-forward width $2d=256$, dropout $0.1$.
\item \emph{Conditional operator.} $\mathbf{D}_0=\mathbf{L}_0\mathbf{L}_0^{\top}$ ($\mathbf{L}_0\in\mathbb{R}^{d\times d/2}$), $\mathbf{S}_0=\mathbf{A}_0-\mathbf{A}_0^{\top}$; the single condition channel uses $\mathbf{D}_1=\mathbf{L}_1\mathbf{L}_1^{\top}$, $\mathbf{S}_1=\mathbf{A}_1-\mathbf{A}_1^{\top}$, giving $\mathbf{G}(u)=-(\mathbf{D}_0+u\mathbf{D}_1)-(\mathbf{S}_0+u\mathbf{S}_1)$ and $\mathbf{K}(u)=\exp[\mathbf{G}(u)]$.
\item \emph{Latent refinement by operator power.} $\tilde{\mathbf{z}}^{(c)}=\mathbf{K}(u)^{k_{\mathrm{ref}}}\mathbf{z}^{(1,c)}$ for each channel $c$, stacked as $\tilde{\mathbf{Z}}\in\mathbb{R}^{C\times d}$ with $k_{\mathrm{ref}}=8$; the same operator is applied identically to every channel.
\item \emph{Residual decoding.} A level feature $\mathbf{r}=\mathrm{GELU}(\mathbf{W}_r\mathbf{x}_{\mathrm{last}})$ ($\mathbf{W}_r\in\mathbb{R}^{d_r\times C}$, $d_r=64$) is concatenated with each channel state into $[\tilde{\mathbf{z}}^{(c)};\mathbf{r}]\in\mathbb{R}^{d+d_r}$; a per-horizon head maps this vector through a hidden width of $256$ to $h\cdot|\mathcal{Q}|$ quantile increments, re-leveled as $\hat{\mathbf{y}}_{t_b+k}^{(q,c)}=\mathbf{x}_{\mathrm{last}}^{(c)}+\Delta_{k,q}^{(c)}$ and collected into $\hat{\mathbf{Y}}_b^{(q)}$, $q\in\mathcal{Q}$.
\end{enumerate}
The training procedure---synthetic event injection, the forward pass above, and the quantile loss $\mathcal{L}=\sum_{q\in\mathcal{Q}}\mathrm{pinball}_q(\hat{\mathbf{Y}}_b^{(q)},\mathbf{Y}_b)+\gamma\,\mathrm{MSE}(\hat{\mathbf{Y}}_b^{(0.5)},\mathbf{Y}_b)$.

\textbf{Configuration.} The encoder Transformer uses the architecture of step 3 (2 layers, 4 heads, $d=128$), with dataset-specific variants: on ETT, cross-channel attention is ablated and the per-channel projection is a two-layer MLP; on Weather and the PrivEM tasks, a learnable variate embedding is added to the channel tokens before attention; on Traffic, the latent is widened to $d=512$ with 8 heads and 12{,}000 windows sampled per epoch at batch size 8. The latent transition is a single shared condition-affine operator (steps 4--5), i.e.\ the mechanism-scale instantiation of Section~\ref{sec:trans}, with $C_u=1$ and no mode library. Model size is 1.56M parameters at $C{=}7$ (1.61M for the ETT encoder variant). PWM is trained \ref{alg:train} with AdamW (lr $5\times10^{-4}$, weight decay $10^{-4}$, batch 32), cosine decay, and 3{,}000 windows sampled per horizon per epoch over 30 epochs (15 in the ECL mechanism study); the horizons $\mathcal{H}=\{96,192,336,720\}$ are trained jointly through shared encoder/transition weights and per-horizon heads, except the conditional ETTh2 variant, which trains only $h{=}96$. $\gamma=2$ for PWM on all datasets.

\textbf{Note on $k_{\mathrm{ref}}$.} The operator exponent is a latent \emph{refinement count}, not a physical time index---the quantile head performs direct multi-horizon decoding, so the power $k_{\mathrm{ref}}{=}8$ is decoupled from the prediction length $h$ (one model serves all four horizons). We chose $k_{\mathrm{ref}}{=}8$ as a middle ground: too few powers ($\lesssim2$) leave the transition nearly inert and conditioning ineffective, while too many over-contract the latent because the relaxation spectrum lies inside the unit circle; this also explains the latent-linearity negative result of Section~\ref{sec:ett}, where $\mathbf{K}$ acts as a refinement map rather than a one-step propagator of the encoder trajectory (the two roles would coincide only under explicit latent-trajectory supervision).

\section{Experiments}\label{sec:exp}

% \subsection{Setup}
\subsection{Datasets and Preprocessing}
\paragraph{Data} We use the UCI Electricity dataset (321 load channels, hourly resolution, 26{,}304 steps over 2012--2014, each channel max-normalized to $[0,1]$) under the standard 70/10/20 split. To test breadth beyond ECL and ETT, we add two further public multivariate benchmarks: Weather (21 meteorological variates, 10-min resolution, 52{,}696 steps) and Traffic (862 road-occupancy channels, hourly, 17{,}544 steps), both under the same split and z-score normalized with train-segment statistics. Finally, we evaluate on \textbf{PrivEM}, a private electricity spot-market dataset of 53 channels of 15-min market data (load, generation and its forecast, node and settlement prices, and two publication-lag features) covering 2025-01-01 to 2026-09-05: 52{,}512 steps after 15-min grid alignment and removal of incomplete segments, split by calendar time (train to 2026-02; validation 2026-03--04; test 2026-05 to 09-05) and retaining 360/59/128 complete days after gap removal.

\paragraph{Tasks} Two forecasting tasks on PrivEM mirror the market publication lags. \emph{Task DA} predicts the actual day-ahead clearing price for the next $h\in\{96,192,336,720\}$ time slots, using the day's published day-ahead forecast price and all other market variables but not the same-day actual real-time price (not yet published), whose lag-96 previous-day value is used instead. \emph{Task RT} predicts the actual real-time clearing price over the same horizons, with all same-day variables available except the actual real-time price itself, whose previous-day value likewise enters.

\paragraph{Unified evaluation protocol} Long-horizon evaluation on multivariate data is sensitive to how test windows are sampled and how normalization is inverted: the reference library's default sliding-window evaluation produced MSE values 100$\times$ larger than a persistence (``predict last observation'') baseline (0.385--0.62 vs.\ 0.004), because per-window re-normalization interacts with low-variance channels in z-score space. We therefore adopt a unified sampling protocol --- starting at the official test boundary, one forecast origin every 96 steps (48--54 origins per horizon, depending on the model's native prediction length), with each model's native checkpoint and predictions de-normalized to the original $[0,1]$ scale --- so the reported numbers are directly comparable across models; the persistence baseline is reported for reference.

\paragraph{Baselines and Metrics} DLinear~\cite{ref2}, PatchTST~\cite{ref3}, TimesNet~\cite{ref9}, iTransformer~\cite{ref4}, TimeMixer~\cite{ref8}, and Chronos-2~\cite{chronos2}, a 120M-parameter pretrained time-series language model, fine tuned with LoRA. MSE/MAE of the median prediction (0.5 quantile) in the original scale; CRPS (Continuous Ranked Probability Score) approximated from quantiles $\{0.1,0.5,0.9\}$ for distributional evaluation.

\subsection{Delay-embedding State Space}
\label{sec:ett}
\begin{figure*}[!t]
\centering
\includegraphics[width=0.86\linewidth]{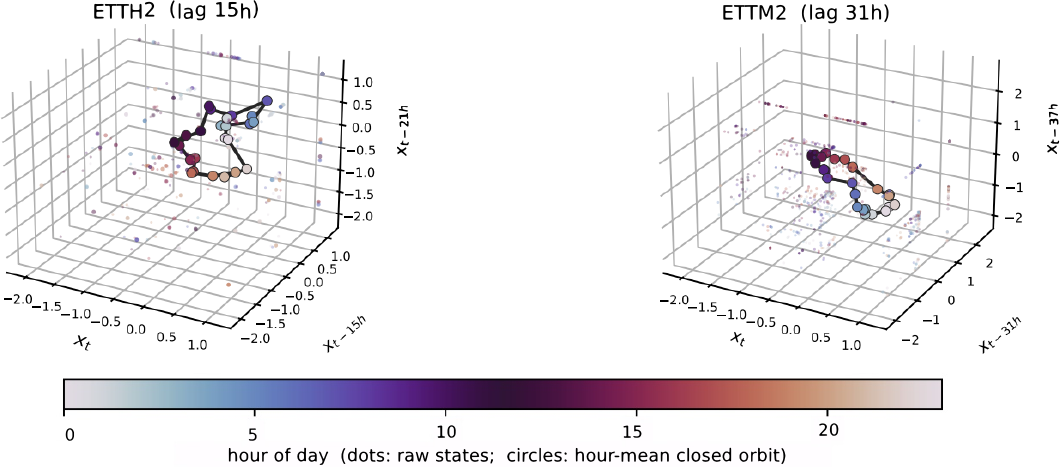}
\caption{Delay-embedding state space of ETTh2/ETTm2 (standardized 4-week windows). 3D view of $(x_t, x_{t-\ell}, x_{t-\ell-6\mathrm{h}})$ with the hour-mean closed orbit overlaid (solid loop, 24 points, 00:00 starred). Variate/lag chosen per dataset at the quarter phase of the daily cycle (raw LULL at $\ell{=}15$h/31h for ETTh2/ETTm2). The daily cycle appears as a closed loop that winds once per 24 h.}
\label{fig:ett_delay}
\end{figure*}

The raw delay-embedding coordinates already exhibit the geometry that Section~\ref{sec:method} parameterizes. Figure~\ref{fig:ett_delay} plots, per dataset, a standardized 4-week window in the coordinates $(x_t, x_{t-\ell}, x_{t-\ell-6\mathrm{h}})$ colored by hour of day, where the lag $\ell$ is chosen near the quarter phase of the daily cycle (correlation of $x_t$ with $x_{t-\ell}$ near zero, opening the loop in projection) and the variate is the one with the cleanest sub-weekly cycle (raw LULL for ETTh2/ETTm2 at $\ell{=}15$/31h). The raw states scatter in a thin tube, and the hour-of-day mean orbit (24 closed points, solid loop; 00:00 marked) winds once per 24 h in both the 3D view (top row, rotated near top-down) and the 2D projection (bottom row): the daily rotation lives directly in the coordinates, while spike episodes depart from the loop and relax back onto it---the contraction that the $D\succeq0$ part of the generator encodes.

\begin{table}[!t]
\caption{MSE/MAE at horizons 96/192/336/720 on the five public benchmarks. Bold: best MSE or MAE in the column within each dataset block.}
\label{tab:public}
\centering
\scriptsize
\setlength{\tabcolsep}{3.5pt}
\begin{tabular}{llcccc}
\toprule
Dataset & Model & 96 & 192 & 336 & 720\\
\midrule
\multirow{6}{*}{\shortstack[l]{ECL\\(321 ch)}}
& DLinear & 0.218/0.293 & 0.208/0.292 & 0.232/0.314 & 0.288/0.361\\
& PatchTST & 0.186/0.268 & 0.188/0.270 & 0.210/0.288 & 0.243/0.315\\
& TimesNet & 0.198/0.290 & 0.264/0.330 & 0.281/0.342 & 0.337/0.372\\
& iTransformer & 0.158/0.242 & 0.159/0.248 & 0.185/0.267 & 0.223/0.297\\
& Chronos-2 & 0.227/0.266 & 0.225/0.273 & 0.260/0.300 & 0.327/0.347\\
& PWM (ours) & \textbf{0.141/0.229} & \textbf{0.152/0.241} & \textbf{0.170/0.257} & \textbf{0.200/0.280}\\
\midrule
\multirow{6}{*}{\shortstack[l]{ETTh2\\(7 ch)}}
& DLinear & 0.333/0.387 & 0.477/0.476 & 0.594/0.541 & 0.831/0.657\\
& PatchTST & 0.302/0.348 & 0.388/0.400 & 0.426/0.433 & 0.431/0.446\\
& TimesNet & 0.340/0.374 & 0.402/0.414 & 0.452/0.452 & 0.462/0.468\\
& iTransformer & 0.297/0.349 & 0.380/0.400 & 0.428/0.432 & \textbf{0.427/0.445}\\
& Chronos-2 & 0.279/0.334 & 0.373/0.389 & 0.444/0.432 & 0.611/0.514\\
& PWM (ours) & \textbf{0.244/0.326} & \textbf{0.302/0.365} & \textbf{0.348/0.396} & 0.444/0.455\\
\midrule
\multirow{6}{*}{\shortstack[l]{ETTm2\\(7 ch)}}
& DLinear & 0.193/0.292 & 0.284/0.362 & 0.369/0.427 & 0.554/0.522\\
& PatchTST & 0.175/0.259 & 0.241/0.302 & 0.305/0.343 & 0.402/0.400\\
& TimesNet & 0.187/0.267 & 0.249/0.309 & 0.321/0.351 & 0.408/0.403\\
& iTransformer & 0.180/0.264 & 0.250/0.309 & 0.311/0.348 & 0.412/0.407\\
& Chronos-2 & 0.223/0.302 & 0.289/0.345 & 0.335/0.372 & 0.451/0.427\\
& PWM (ours) & \textbf{0.155/0.254} & \textbf{0.199/0.288} & \textbf{0.243/0.320} & \textbf{0.314/0.366}\\
\midrule
\multirow{6}{*}{\shortstack[l]{Weather\\(21 ch)}}
& DLinear & 0.196/0.256 & 0.239/0.299 & 0.281/0.331 & \textbf{0.345}/0.382\\
& PatchTST & 0.175/0.218 & 0.224/0.258 & 0.279/0.299 & 0.352/0.345\\
& TimesNet & 0.171/0.221 & 0.225/0.264 & 0.281/0.303 & 0.356/0.352\\
& iTransformer & 0.175/0.216 & 0.224/0.257 & 0.282/0.299 & 0.361/0.352\\
& Chronos-2 & 0.290/0.240 & 0.314/0.282 & 0.364/0.322 & 0.462/0.380\\
& PWM (ours) & \textbf{0.167/0.209} & \textbf{0.215/0.253} & \textbf{0.271/0.293} & 0.348/ \textbf{0.343}\\
\midrule
\multirow{6}{*}{\shortstack[l]{Traffic\\(862 ch)}}
& DLinear & 0.697/0.429 & 0.647/0.407 & 0.653/0.410 & 0.694/0.429\\
& PatchTST & 0.458/0.298 & 0.469/0.301 & 0.483/0.307 & 0.517/0.326\\
& TimesNet & 0.604/0.317 & 0.626/0.324 & 0.638/0.339 & 0.674/0.345\\
& iTransformer & \textbf{0.393/0.268} & \textbf{0.416/0.278} & \textbf{0.429}/0.284 & \textbf{0.462}/0.301\\
& Chronos-2 & 0.567/0.300 & 0.547/0.294 & 0.560/0.303 & 0.605/0.330\\
& PWM (ours) & 0.404/0.272 & 0.427/0.282 & 0.433/\textbf{0.283} & 0.463/\textbf{0.297}\\
\bottomrule
\end{tabular}
\end{table}

\subsection{Headline Comparisons on Benchmarks}
\paragraph{Public datasets}
Table~\ref{tab:public} aggregates the five public benchmarks---ECL, ETTh2, ETTm2, Weather, and Traffic---at different horizons. All the results follow the TSLib \cite{wang2024tssurvey} protocol.
Table~\ref{tab:public} reports MSE/MAE at $h\in\{96,192,336,720\}$ on the five public benchmarks. PWM attains the best MSE at all four horizons on ECL and ETTm2, at $h\le336$ on ETTh2 and Weather, and is second to iTransformer on Traffic at every horizon; its advantage is markedly larger on the electricity benchmarks than on others. Among the electricity datasets, PWM improves MSE over the strongest baseline by 10.7\%, 4.5\%, 8.2\%, and 10.5\% on ECL (vs.\ iTransformer, 0.141--0.2), by 11.4\%--21.9\% on ETTm2 with the margin widening from 11.4\% at $h=96$ to 21.9\% at $h=720$ (vs.\ PatchTST, 0.155--0.314), and by 12.5\%--19.0\% on ETTh2 at $h\le336$ (over Chronos-2 at $h\le192$ and iTransformer at $h=336$), where it is second only at $h=720$ (0.444 vs.\ 0.427). On the non-electricity benchmarks the gains are smaller: on Weather, PWM wins $h\le336$ by 2.3\%--4.0\% and trails DLinear by only 0.9\% at $h=720$ (0.348 vs.\ 0.345); on Traffic, iTransformer is best at all horizons and PWM is second, within 2.8\% (0.404--0.463), yet PWM attains the best MAE at $h\in\{336,720\}$. In terms of MAE, PWM is best at all horizons on ECL, ETTm2, and Weather, at $h\le336$ on ETTh2, and at $h\in\{336,720\}$ on Traffic. 

\paragraph{Price Forecasting on PrivEM}\label{sec:gd}
The tasks on PrivEM are the deployment-relevant evaluation: forecasting actual clearing prices one to 7.5 days (15-minute resolution) ahead under market-publication information constraints. All models receive identical inputs respecting the constraints---for Task DA (day-ahead settlement price) the published day-ahead prices and all other market variables except the same-day actual real-time price (replaced by its previous-day value); for Task RT (real-time settlement price) all same-day variables except the real-time price itself (likewise lagged). 
\begin{table}[!htp]
    \centering
    \footnotesize
    \caption{MSE/MAE on the PrivEM (z-score space, lookback 96, calendar split, test = 2026-05-01 to 09-05; 11.6--12.2k test windows per horizon). Boldface: the best MSE/MAE in the column.}
    \label{tab:privem}
    \scalebox{0.85}{
    \begin{tabular}{llcccc}
    \toprule
    Task & Model & 96 & 192 & 336 & 720\\
    \midrule
    \multirow{6}{*}{\shortstack[l]{Task DA\\(day-ahead)}}
    & Chronos-2 & 1.101/0.723 & 1.319/0.778 & 1.634/0.822 & 2.558/0.920\\
    & DLinear & 0.555/0.504 & 0.754/0.605 & 0.940/0.686 & 1.197/0.796\\
    & PatchTST & 0.503/0.474 & 0.647/0.557 & 0.808/0.624 & 1.056/0.721\\
    & TimesNet & 0.532/0.514 & 0.742/0.613 & 0.993/0.711 & 1.463/0.866\\
    & iTransformer & 0.441/0.450 & 0.550/0.514 & 0.681/0.573 & \textbf{0.868/0.649}\\
    & PWM (ours) & \textbf{0.405/0.433} & \textbf{0.510/0.498} & \textbf{0.630/0.554} & 0.872/0.654\\
    \midrule
    \multirow{6}{*}{\shortstack[l]{Task RT\\(real-time)}}
    & Chronos-2 & 2.193/0.990 & 2.298/1.011 & 2.523/1.046 & 3.183/1.079\\
    & DLinear & 1.536/0.805 & 1.598/0.820 & 1.627/0.826 & 1.729/0.861\\
    & PatchTST & 1.597/0.858 & 1.658/0.867 & 1.732/0.886 & 1.668/0.867\\
    & TimesNet & 1.494/0.810 & 1.982/0.939 & 2.097/0.964 & 1.776/0.907\\
    & iTransformer & 1.572/0.847 & 1.667/0.880 & 1.682/0.879 & 1.635/0.869\\
    & PWM (ours) & \textbf{1.234/0.731} & \textbf{1.378/0.779} & \textbf{1.473/0.810} & \textbf{1.545/0.837}\\
    \bottomrule
    \end{tabular}
    }
\end{table}

Table~\ref{tab:privem} reports MSE/MAE on PrivEM. PWM attains the best MSE on seven of the eight horizon--task combinations and the best MAE in the same seven settings; the only exception is Task DA at $h=720$, where iTransformer is marginally ahead (0.868 vs.\ 0.872 MSE; 0.649 vs.\ 0.654 MAE). On Task DA, PWM improves MSE over the strongest baseline (iTransformer) by 8.2\%, 7.3\%, and 7.5\% at $h=96$, 192, and 336 (0.405 vs.\ 0.441, 0.510 vs.\ 0.550, 0.630 vs.\ 0.681). On Task RT, where all models obtain substantially higher errors than on Task DA, PWM leads by larger margins at every horizon: MSE is 17.4\%, 13.8\%, 9.5\%, and 5.5\% below the best baseline (TimesNet at $h=96$, DLinear at $h\in\{192,336\}$, iTransformer at $h=720$), and MAE is best throughout (e.g., 0.731 vs.\ 0.805 at $h=96$). TimesNet is the least stable on Task RT, with non-monotonic MSE across horizons. PWM degrades most gracefully, and its advantage is consistent on the harder real-time task and at short-to-mid horizons on the day-ahead task.

\subsection{Conditional Forecasting: Synthetic Load-Shedding Events}
To test the central claim---conditioning through the transition---we use a \emph{semi-synthetic} protocol: the load series are real ECL data; only the shedding events are synthetic, injected under a fixed, seed-controlled rule (Section~\ref{sec:event}).
\begin{table}[]
    \centering
\scalebox{0.9}{
\begin{tabular}{lccc}
\toprule
Metric & Unconditional & Conditional & Gain\\
\midrule
Event-window MSE (median) & 2.196 & 2.089 & \textbf{$+4.9\%$}\\
Event-window CRPS (quantile) & 1.094 & 0.767 & \textbf{$+29.9\%$}\\
Full-test MSE (median) & 1.931 & 1.878 & $+2.8\%$\\
\bottomrule
\end{tabular}
}
\caption{Conditional vs.\ unconditional PWM in per-channel z-score space under synthetic shedding events (ECL, $h{=}96$). ``Gain'' is the relative improvement; the text reports the corresponding signed change.}
\label{tab:cond}
\end{table}

The synthesis is a necessity rather than a simplification: evaluating conditional forecasts requires events whose timing, depth, and channel coverage are known exactly, and real load traces carry no such ground truth. Each protocol parameter has an operational reading. \emph{Frequency}: an event starts with probability 0.003 per hourly step---an expected inter-event gap of ${\approx}333$ hours, i.e.\ roughly one event every two weeks. \emph{Depth}: while an event is active, the load of each affected channel is scaled by $(1-\eta)$ with $\eta=0.15$, a 15\% suppression. \emph{Coverage and duration}: each event hits a uniformly random quarter of the 321 channels ($\approx$80 customers) and lasts 8--24 hours. \emph{Information structure}: events are drawn from a random seed independent of the load process (exogenous), and the event indicator $u$ is observed at forecast issue time and held constant over the horizon. Because the suppression is already present in the tail of the lookback window, this corresponds to an ongoing scheduled event whose continuation over the horizon is signalled to the model---not to an unanticipated future shock.
%TODO: reconcile the test-time frequency (0.003 per step) with the training p_ev=0.02 per batch in Algorithm 1; they are not the same randomization unit.

The indicator $u$ forms the single condition channel. Since the same operator $\mathbf{K}(u)$ is applied identically to every channel (Section~\ref{sec:impl}), the scalar $u$ cannot by itself identify which channels are affected: the event mask is conveyed by the suppressed channels in the lookback, while $u$ signals that an event is active and modulates the dynamics uniformly across channels. Here ``unconditional'' denotes the \emph{same trained model evaluated with $u=0$} (a condition ablation), not a separately trained baseline. The conditional model is trained with the same injection protocol applied consistently to both inputs and forecast targets; we found this train--test protocol consistency to be critical, as injecting events into inputs but not into targets produced negative gains. Three caveats bound the strength of the claim: (i) the protocol is identical in training and test, so the reported gain measures in-distribution conditioning ability, not generalization to unseen event magnitudes or patterns; (ii) the comparison is against the model's own condition ablation, not against input-concatenation conditioning; and (iii) changing $u$ while holding the lookback fixed does not undo the suppression already visible in the input, so this is a condition ablation rather than a physically complete counterfactual intervention.
%TODO: to support the Abstract/Introduction claim that transition-conditioning beats input concatenation, add one input-concatenation baseline with the same encoder and parameter budget.

Table~\ref{tab:cond} reports the event-window comparison over 1,843 event windows on the test segment.
%TODO: define "event window" (forecast origin, event, or origin--channel pair); 1,843 is not derivable from the stated 0.003 step probability and the ECL test length without this definition.
Conditioning through the transition yields measurable gains concentrated in event windows, and the distributional gain (CRPS, $-29.9\%$) is far larger than the point gain (MSE, $-4.9\%$): the conditional model shifts its predictive distribution where the event changes the dynamics, while the median path moves less. This matches the design of the loss in Eq.~\ref{eq:loss}: the median is additionally regularized by the $\gamma=2$ MSE term, which anchors it, whereas the $0.1$ and $0.9$ quantiles are driven only by the pinball loss and shift more freely with the condition signal.

\subsection{Conditioned Generator Structure and a Null Conditional Gain}
\begin{figure*}[!t]
\centering
\includegraphics[width=0.9\linewidth]{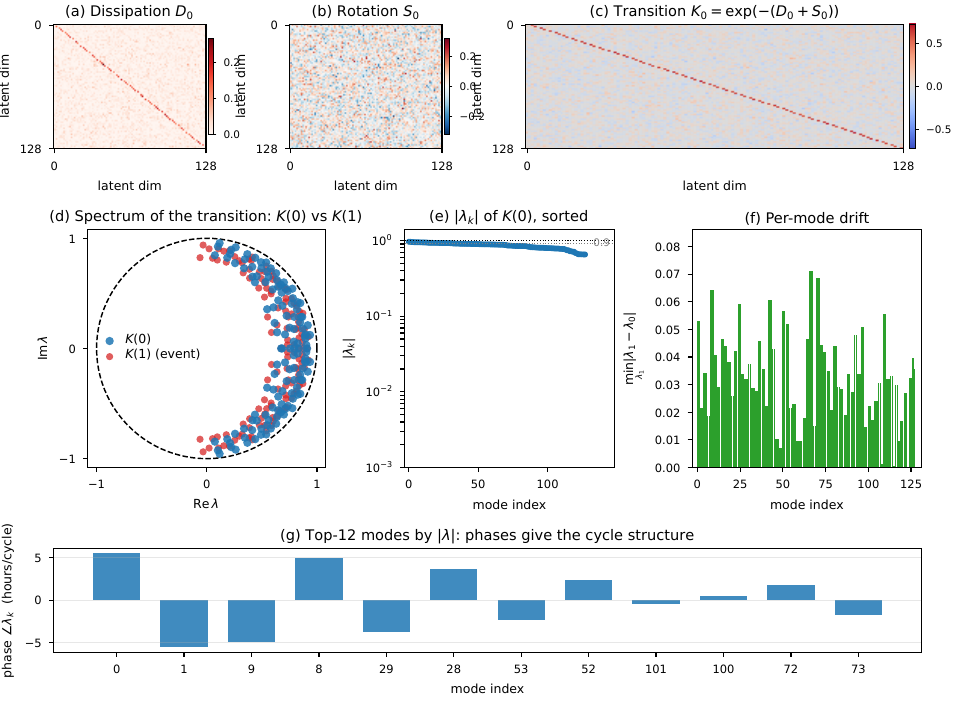}
\caption{Learned generator structure on ETTh2 ($K(u)=\exp[-(\mathbf{D}_0+u\mathbf{D}_1)-(\mathbf{S}_0+u\mathbf{S}_1)]$, Section~\ref{sec:param}). (a) relaxation $\mathbf{D}_0=\mathbf{L}_0\mathbf{L}_0^\top$; (b) recurrence $\mathbf{S}_0=\mathbf{A}_0-\mathbf{A}_0^\top$; (c) transition $K_0$ heatmap; (d) spectrum of $K(u_{\mathrm{ev}})$ vs.\ $K(0)$ (unit circle); (e) eigenvalue magnitudes sorted (relaxing oscillatory modes); (f) per-mode drift under the event; (g) phases of the top-12 modes. 49/128 modes have $|\lambda|>0.9$, all $\leq 0.963$; $K(u_{\mathrm{ev}})$ lowers mean $|\lambda|$ by 0.021.}
\label{fig:ett_kj}
\end{figure*}
%TODO: the original caption used K(1), while training/experiments use u=eta=0.15. Either relabel to K(eta) with the measured numbers, or state explicitly that u is normalized by eta in the diagnostic so that K(1) means K(eta).

The conditionally trained PWM on ETTh2 ($h{=}96$; events on 2 of 7 channels, $\eta{=}0.15$, 8--24 h, injected into both inputs and targets; same base schedule) learns a structured generator pair. Eigen-decomposition of the 128-d $\mathbf{K}(0)$ (Fig.~\ref{fig:ett_kj}(a)--(c)) shows 49 of 128 modes (38\%) with $|\lambda|>0.9$ and none above 0.963; modes form complex-conjugate pairs, i.e., sustained yet relaxing oscillations---the relaxation--recurrence signature ($\mathbf{D}_0\succeq0$ sets the decay, skew $\mathbf{S}_0$ the phase). The event operator shifts per-mode magnitudes down by 0.021 on average (largest drift 0.071; Fig.~\ref{fig:ett_kj}(d)--(f)): conditioning mildly increases relaxation and re-weights recurrence while preserving the spectral layout---a mechanism-level response to the event signal. This structure, however, does not translate into end-to-end event-window accuracy on ETTh2: over 2{,}814 test event windows the gain is null (MSE 0.238 with $u=\eta$ vs.\ 0.237 with $u=0$, $-0.13\%$), echoing the ECL finding that conditioning gains are implementation-sensitive and not robust at mechanism scale. We report the operator-level structure as evidence that the condition mechanism is \emph{learnable}, and the null end-to-end gain as an honest bound on its current utility.

\subsection{The Factor-Isolation Screen}\label{app:factor}
\begin{table*}[!t]
\caption{Factor-isolation screen: average percentage change in test MSE vs.\ the shared cross-channel baseline ($d{=}128$, 4 heads, 3{,}000 sampled windows per epoch, batch 32), averaged over $h\in\{96,192,336,720\}$; the first two rows give the horizon-averaged MSE for scale. Each factor is toggled alone; ``$+$full'' combines all three; ``$+$d512$+$sub12k'' is the vemb-free wide combination (run on Traffic, batch 8). Bold: most negative change per column. The selected per-dataset configurations and their average gap to iTransformer are shown in the last row.}
\label{tab:factor}
\centering
\scriptsize
\setlength{\tabcolsep}{5pt}
\begin{tabular}{lcccc}
\toprule
 & Weather (21 ch) & Traffic (862 ch) & PrivEM DA (53 ch) & PrivEM RT (53 ch)\\
\midrule
shared baseline, avg MSE & 0.258 & 0.462 & 0.669 & 1.871\\
iTransformer, avg MSE & 0.261 & 0.425 & 0.635 & 1.639\\
\midrule
$+$vemb & $\mathbf{-3.4\%}$ & $+3.5\%$ & $\mathbf{-10.2\%}$ & $\mathbf{-24.9\%}$\\
$+$d512 & $+8.8\%$ & $-6.3\%$ & $+7.9\%$ & $+16.6\%$\\
$+$sub12k & $+1.8\%$ & $-4.9\%$ & $+9.5\%$ & $+29.5\%$\\
$+$full (all three) & $+5.9\%$ & $+18.0\%$ & $+6.0\%$ & $-16.3\%$\\
$+$d512$+$sub12k (no vemb) & --- & $\mathbf{-6.5\%}$ & --- & ---\\
\midrule
selected (avg $\Delta$ vs.\ iTransformer) & $+$vemb: $-4.2\%$ & d512$+$sub12k: $+1.6\%$ & $+$vemb: $-5.6\%$ & $+$vemb: $-14.2\%$\\
\bottomrule
\end{tabular}
\end{table*}
%TODO: all entries are single-seed; deltas below ~2% are within seed noise. Consider a second seed or an explicit caveat.

This appendix documents the screen summarized in Table~\ref{tab:factor}. It is a controlled one-factor-at-a-time grid against a shared cross-channel baseline: $d{=}128$, 4 attention heads, 3{,}000 sampled windows per horizon per epoch, batch 32, 30 epochs, single seed, with data protocol and evaluation identical to the corresponding main-table rows (TSLib borders and z-space for Weather/Traffic; the PrivEM calendar split of Table~\ref{tab:privem}). The factors are: \textbf{$+$vemb}, a learnable variate embedding (one $d$-dimensional vector per channel, $0.02\,\mathcal{N}(0,1)$-initialized, added to the channel tokens before cross-channel attention---iTransformer-style channel identity; without it the encoder is permutation-symmetric across channels); \textbf{$+$d512}, a widened latent ($d{=}512$, 8 heads; 8.9M vs.\ 1.7M parameters on Traffic); \textbf{$+$sub12k}, full-epoch sampling (12{,}000 windows per epoch); and \textbf{$+$full}, all three combined. On Traffic every $d{=}512$ run uses batch 8---at 862 channels the attention backward allocates a ${\sim}27$ GiB score tensor at batch 32, exceeding the 40 GB A100 together with the remaining activations---which is the only protocol deviation.

On the 53-channel PrivEM RT task the same $+$full combination behaves in the opposite way: it recovers most of the variate embedding's gain ($-16.3\%$ vs.\ $-24.9\%$; 1.398 vs.\ 1.234 at $h{=}96$) even though capacity and exposure each hurt severely when toggled alone ($+16.6\%$ and $+29.5\%$). At this channel count the channel-identity pathway dominates the wide configuration's overfitting---the mirror image of Traffic, where the channel-identity pathway poisons the wide configuration.

\section{Conclusion}\label{sec:concl}
This paper began from a mechanism rather than an architecture. In electricity markets, the intensification of the supply--demand contradiction, a widening gap and violent price fluctuation, is formalized as a physical prior: amplitude-preserving rotation for intensification--relaxation cycles and amplitude-dissipating contraction for mean-reverting relaxation. PWM carries this prior into Koopman theory: the generator of the condition-affine operator is parameterized as dissipation plus rotation, yielding a fully physically-parameterized Koopman linear system. Experimentally, PWM attains the best point performance among supervised baselines on most public benchmarks and on both tasks of the private spot-market deployment (PrivEM); the conditional capability is validated by event injection, and the constructed $\mathbf{K}$ bounds and damps multi-step rollouts ($\sigma_{\max}=1.0$). We are equally explicit about the limitations: the conditional mechanism is training-unstable at mechanism scale, and the injected events are in-distribution by construction. Production-scale conditional runs, and real market-event validation are the immediate next steps. The broader lesson stands regardless of these limitations: when a domain offers a physical account of its own dynamics, embedding that account as structure inside a linear-operator formalism is a viable path to forecasts that are accurate, bounded by construction, and auditable by construction.

% 

% \section*{Acknowledgment}
% The authors would like to thank the anonymous reviewers for comments that materially improved the evaluation protocol and the honesty of the reported claims.

\bibliographystyle{IEEEtran}
\bibliography{ref}

\end{document}